\documentclass[a4paper, 12pt]{article}
\usepackage{comment} 
\usepackage{mathtools}
\usepackage[nointegrals]{wasysym}
\usepackage{fullpage} 
\usepackage{graphicx}
\usepackage{enumitem}
\usepackage{cite}
\usepackage{multicol}
\usepackage[perpage]{footmisc} 
\usepackage{sectsty}
\sectionfont{\large}
\usepackage{graphicx}
\usepackage{subcaption}
\usepackage{bm}
\usepackage{float}
\usepackage{amsmath}
\usepackage[utf8]{inputenc}
\usepackage{amssymb}
\usepackage{mathrsfs}
\usepackage{wrapfig}
\usepackage{enumitem}
\usepackage[english]{babel}
\usepackage{comment}
\usepackage{bbold}  
\usepackage[usenames,dvipsnames]{xcolor} 
\usepackage{xcolor,hyperref}
\usepackage{setspace}
\usepackage{abstract}
\usepackage[font=footnotesize,labelfont=bf]{caption}
\usepackage{tablefootnote}

\usepackage[T1]{fontenc}
\usepackage[margin=0.94in]{geometry}
\usepackage{enumitem}
\usepackage{graphicx}
\usepackage{subcaption}
\usepackage{xcolor}
\usepackage{amssymb}

\numberwithin{equation}{section}

\begin{document}
\null\hfill {IPMU26-0045} \\
\vspace*{\fill}

\vspace*{\fill}
\begin{center}
    \Large{\textbf{Embracing Complexity:}}\\
    \Large{\textbf{A prescription to live with complex extensions of gravity}}

    \normalsize\textsc{Stephon H. Alexander$^{1}$, Anamaria Hell$^{2}$}
\end{center}

\begin{center}
     $^{1}$ \textit{Department of Physics, Brown University,\\ Providence, RI 02912, USA}\\
    $^{2}$ \textit{Center for Data-Driven Discovery, \\
Kavli Institute for the Physics and Mathematics of the Universe (WPI),
UTIAS,\\ The University of Tokyo, Chiba 277-8583, Japan}
\end{center}
\thispagestyle{empty} 

\renewcommand{\abstractname}{{\textcolor{Black}{Abstract}}}
\begin{abstract}
We study complex extensions of gravitational theories within a perturbative framework. Such theories are particularly appealing due to their polynomial structure, which offers a natural path to quantize gravity. However, their actions are complex, and thus require additional conditions to avoid pathologies. In this work, we revisit the conditions under which such  theories can be made real. We first study Ashtekar's self-dual theory in flat and de Sitter backgrounds. We show that if one expresses the action in terms of the propagating modes, one needs only to require that the densitized triad is real to guarantee the reality of the action.  We then then include a scalar field into the analysis, derive the Mukhanov-Sasaki equation, and demonstrate that in this case the field itself has to be real in addition to the reality of the densitized triad. Finally, we provide a general prescription to make complex extensions of gravity physically viable, clarifying that it is possible to live with complex actions of gravity if one applies appropriate conditions. 
\end{abstract}

\vfill
\small

\vspace*{\fill}
\noindent \href{mailto:stephon_alexander@brown.edu }{{stephon\_alexander@brown.edu }}\\
\href{mailto:anamaria.hell@ipmu.jp}{{anamaria.hell@ipmu.jp}}\\
\clearpage
\pagenumbering{arabic} 
\newpage

\tableofcontents
\newpage
\section{Introduction}

One of the central puzzles in modern physics is how to quantize gravity. The Einstein-Hilbert formulation of general relativity (GR) describes gravitational phenomena in one of the simplest and most elegant ways. Yet, as a field theory, it is incomplete. While it is well behaved for one loop corrections \cite{tHooft:1974toh}, this property is lost for higher orders, making GR a non-renormalizable theory \cite{Goroff:1985th}. Moreover, this theory is non-polynomial. These complications pose a major challenge to quantize gravitational theories, in strong contrast to the polynomial structure of electrodynamics and Yang-Mills theory. This has motivated numerous programmes to quantize gravity, including string theory, M-theory, supergravity, loop quantum gravity, and non-commutative and discreete gravity approaches. Yet, despite extensive efforts, the question, \textit{What is the theory of quantum gravity that could underpin our Universe?}, is so far unresolved.

Among the possible approaches to quantize gravity, canonical quantization provides a natural path. In essence, this approach relies on writing GR in the  Arnowitt-Deser-Misner (ADM) formalism, in which the manifold is decomposed into 3-dimensional space-like surfaces parametrized by a time parameter \cite{Arnowitt:1962hi}. With the help of the Dirac-Bergmann algorithm \cite{Bergmann:1949zz, Dirac:1950pj, Anderson:1951ta, Dirac:1958sc, DiracC}, one can then formulate the theory in the Hamiltonian formalism. The key equation that naturally arises in the quantum theory is the Wheeler-DeWitt equation, which states that the Hamiltonian operator acting on the wave functional vanishes \cite{DeWitt:1967yk}. This has shown promise in cosmological applications, giving rise to the Hartle-Hawking solution \cite{ Hartle:1983ai}. At the same time, solving the Wheeler-De Witt equation in general settings is non-trivial. An especially intriguing possibility to resolve this issue is to write GR in the Ashtekar formulation \cite{Ashtekar:1986yd, Ashtekar:1987gu}. 

In terms of the Ashtekar variables, GR takes a particularly convenient form of a SU(2) gauge theory which is polynomial \footnote{Note that the idea of GR as a gauge theory was first proposed in \cite{Utiyama:1956sy}. }, giving rise to the exact solutions in the Wheeler-DeWitt equation. In the presence of a cosmological constant, it admits a fully non-perturbative solution, known as the Chern-Simons-Kodama state \cite{Kodama:1990sc}. This state describes gravitons propagating on the de Sitter background \cite{ Smolin:2002sz, Freidel:2003pu}, provides a natural way to couple bosons and fermions to gravity \cite{Alexander:2003wb, Alexander:2022vpn}, and reproduces both Hartle-Hawking and Vilenkin wave functions  \cite{Paternoga:2000cb, Magueijo:2020ugp, Alexander:2020ymj, Magueijo:2020qcj}. Although it was pointed out that such a state is not normalizable \cite{Witten:2003mb}, recently it was shown that such a state is perturbatively normalizable \cite{Alexander:2022ocp, Alexander:2025qrq}. At the same time, this theory is complex, relying on the self-dual formulation of the spin-connection \cite{Jacobson:1987yw, Jacobson:1988yy, Samuel:1987td}. While the issue of complex metric is interesting on its own when defining a quantum theory \cite{Kontsevich:2021dmb, Witten:2021nzp}, it is nevertheless natural to ask whether one could live with Ashtekar's complex theory of gravity and control it under certain conditions, or the theory should be avoided from the very beginning.

So far, two key approaches have emerged to address this question. The first one restricts the theory to a real formulation by replacing the imaginary $i$ in the Ashtekar's action by a real parameter $\beta$, called the Barbero-Immirzi parameter \cite{BarberoG:1994eia, BarberoG:1994fcp, Holst:1995pc, Immirzi:1996di}. However, this leads to the loss of the polynomial constraints, which makes the original formalism attractive in the first place. The second approach preserves the polynomial constraints by studying the complex theory directly, and imposes the \textit{reality conditions} \cite{Jacobson:1988qta} (See also \cite{Jacobson:1988yy, Thiemann:1995ug, Ashtekar:1995qw, Pons:1999xt,Bethke:2011ru, Bethke:2011kx,  Delfino:2012zy, Sahlmann:2023xle, Alexander:2025qrq, Alexander:2026fwt}). For the self-dual action, the reality conditions consist of two sets, and are imposed on the canonical variables in the theory -- the densitized triad and the gauge field. The first reality condition requires the densitized triad to be real, and as a result leads to the reality of the spatial 3-metric. The second set of conditions relates the gauge field to the spin connection such that the extrinsic curvature becomes real. By imposing the two sets, one recovers standard GR with two propagating degrees of freedom.

However promising, the reality conditions are known to be difficult to implement, especially when one departs from the simplest theories. As pointed out in \cite{Krasnov:2020zfi}, the standard set of reality conditions does not hold if GR is modified. Yet, specific guidance on how to find the appropriate conditions is still missing. In this work, we will address this gap. In particular, we will show that the appropriate reality conditions naturally emerge if one expresses the action in terms of its propagating degrees of freedom, and provide a simple three-step prescription to do so, which takes its roots from the approaches to study propagating modes in real field theories and theories of gravity \cite{Hell:2026blj}. By studying the Ashtekar's self-dual gravity in Minkowski and de Sitter backgrounds we will show that this approach leads to the need to impose only the reality conditions on the densitized triad, thus reducing the overall set of the reality conditions that are usually imposed by hand. In addition, we will then demonstrate how this approach applies in the presence of external matter, as well as more general deformations.

This work is organized as follows: In Section \ref{SecII} we will introduce the Ashtekar's self-dual action and study the perturbations around Minkowski and de Sitter spacetimes, demonstrating the approach that leads to the minimal set of the reality conditions. In Section \ref{scalar field coupling} we will show how this procedure generalizes in the presence of external fields, by studying the theory in the presence of a scalar field with a potential. In Section \ref{SecIV} we will provide a general 3-step prescription to find the minimal set of reality conditions for complex theories of gravity. In Section  \ref{SecV} we will apply this to an example of complexified gravity with a polynomial deformation, and finally summarize and discuss our findings in Section \ref{Discussion}.

\section{Perturbations of the Ashtekar's self-dual action }\label{SecII}

Ashtekar's self-dual action can be obtained from several first-order theories of gravity, including Einstein-Cartan, Holst, and Pleba\'nski theories \cite{Plebanski:1977zz,Jacobson:1988yy, Holst:1995pc, Mercuri:2007ki}. It can also be related to pure-connection formulations of GR and chiral deformations preserving two local gravitational degrees of freedom \cite{Capovilla:1989ac, Krasnov:2007cq, Krasnov:2011pp}. This relation to different theories of gravity makes Ashtekar's gravity a natural starting point for analyzing the reality conditions. In the canonical form and in the presence of a cosmological constant, the action is given by \cite{Celada:2016jdt, Sahlmann:2023eqt}: 
\begin{equation}\label{actionLambda}
       S[E^a_i, A_a^i]=\frac{1}{i}\int d^4x\left[E_i^a\dot{A}^i_a-\frac{i\Tilde{N}}{2}\varepsilon^{ijk}E_i^aE_j^b\left(F_{kab}+\frac{\Lambda}{3}\varepsilon_{abc}E^c_k\right)+\lambda^iD_aE^a_i+N^aE_i^bF^i_{ba}\right].
\end{equation}
In the above expression, $E^a_i$ and $A^i_a$ are the canonical fields, and a dot denotes the derivative with respect to time.  The Latin letters $a,b,c,...$ denote the spatial indices, while letters such as $i,j,k,...$ are the internal indices corresponding to the gauge group of $A^i_a$. The field $E^a_i$ is the densitized triad,
which is related to the triad $e^a_i$ that makes up the spatial metric $h_{ab}=\delta_{ij}e^i_{a}e^j_{b}$ in the following way: 
\begin{equation}
    E_i^a=\sqrt{h} e^a_i, \qquad h=\det{h_{ab}}. 
\end{equation}
In addition, in (\ref{actionLambda}), $\Tilde{N}=\frac{N}{\sqrt{h}}$ is the densitized lapse, $\Lambda$ is the cosmological constant, $N^a$ is the shift, and $\lambda^i$ are the Lagrange multipliers enforcing the Gauss law. Similarly to electrodynamics and Yang-Mills theory, this theory has a field strength tensor $F_{ab}^i$:
\begin{equation}
    F^i_{ab}=\partial_a A_b^i-\partial_b A_a^i + \varepsilon^{ijk}A_a^jA_b^k, 
\end{equation}
 and a covariant derivative which is given by:
\begin{equation}
    D_a E^a_i=\partial_a E^a_i+\varepsilon_{ijk}A_a^jE^{ak},
\end{equation}
with $\varepsilon_{ijk}$ being the Levi-Civita symbol. 

The canonical variables and Lagrange multipliers in the self-dual action expression are complex, leading to an overall complex action.  Through the Hamiltonian analysis, one can verify it describes four degrees of freedom, among which two correspond to the imaginary part of the fields and two correspond to the real part. Nevertheless, by imposing the following two sets of reality conditions:
\begin{equation}\label{relcond}
    \Bar{E}^a_i=E^a_i,\qquad \text{and}\qquad A^i_a+\Bar{A}^i_a=2\Gamma^i_a, 
\end{equation}
these modes rearrange in such a way that the theory reduces to General Relativity. Since the densitized triad is directly related to the co-triad, the first condition requires the spatial metric to be real. The second condition is slightly more complicated. It involves the gauge field, spin connection and the extrinsic curvature. The spin connection is related to the co-triad in the following way:
\begin{equation}
    \Gamma^i_a=-\frac{1}{2}\varepsilon^{i}_{\;\;jk}e^{bj}\left(\partial_a e^k_{\;b}-\prescript{(3)}{}{\Gamma}^c_{ab}e^k_{\;c}\right),
\end{equation}
where
\begin{equation}
    \prescript{(3)}{}{\Gamma}^c_{ab}=\frac{1}{2}h^{cd}\left(\partial_ah_{bd}+\partial_bh_{ad}-\partial_dh_{ab}\right)
\end{equation}
are the Christoffel symbols of the 3-metric. The extrinsic curvature is given by:
\begin{equation}
    K^i_a=K_{ab}e^{bi},\qquad K_{ab}=\frac{1}{2N}\left[\dot{h}_{ab}- \prescript{(3)}{}{\nabla}_aN_b-\prescript{(3)}{}{\nabla}_bN_a\right]. 
\end{equation}
In terms of these two quantities, the connection can be written as:
\begin{equation}
    A^i_a=\Gamma^i_a+iK^i_a. 
\end{equation}
The first reality condition, which imposes the reality of the densitized triad, implies that $\Gamma^i_a$ is real. Hence, the second condition is a requirement that the extrinsic curvature $K^i_a$ is real. 

Usually, both sets of conditions (\ref{relcond}) are imposed on a complexified theory by hand. However, in this section, we will show that only one of them is actually sufficient. In particular, by writing the theory in terms of its propagating modes around the Minkowski and de Sitter backgrounds, we will show that the natural reality condition that emerges and is necessary to make the theory real is the reality of the densitized triad.

\subsection{Minkowski spacetime}

To study flat spacetime, we set $\Lambda$ to zero in (\ref{actionLambda}). The background values for the canonical fields which solve the equations of motion are given by:
\begin{equation}
    \prescript{(0)}{}{E}_i^{a}=\delta^a_i,\qquad \prescript{(0)}{}{A}_a^{i}=0, 
\end{equation}
with 
\begin{equation}
    \Bar{N}=1,\qquad N^a=0\qquad \text{and}\qquad \lambda^i=0. 
\end{equation}
Let us now perturb around these background values by writing the canonical variables as: 
\begin{equation}
    E^a_i=  \prescript{(0)}{}{E}_i^{a}+\delta E^a_i\qquad \text{and}\qquad A_a^i=
      \prescript{(0)}{}{A}_a^{i}+\delta A_a^i,
\end{equation}
where $\delta E^a_i$ and $\delta A_a^i$ are the perturbations: 
\begin{equation}
    \delta E^a_i\equiv l_{ai}+p_{ai},\qquad  \text{and}\qquad \delta A_a^i\equiv  a_{ai}+b_{ai},
\end{equation}
with $l_{ai}, a_{ai}$ and  $p_{ai}, b_{ai}$ denoting respectively their symmetric and antisymmetric parts. In all further decompositions, we will follow the convention that for the antisymmetric part of the fields, the spatial index comes first, and the internal group index second. These quantities can be further decomposed according to the group of spatial rotations:
\begin{equation}\label{decM}
  \begin{split}
      l_{ab}&=P_{ab}\chi+\frac{1}{3}\delta_{ab}l+l_{b,a}+l_{a,b}+h_{ab}^T\\
      p_{ab}&=p_{b,a}-p_{a,b}+\varepsilon_{abc}\psi_{,c}\\
      a_{ab}&=P_{ab}\sigma+\frac{1}{3}\delta_{ab}\nu+a_{a,b}+a_{b,a}+a_{ab}^T\\
      b_{ab}&=b_{b,a}-b_{a,b}+\varepsilon_{abc}\mu_{,c}, 
  \end{split}
\end{equation}
where $P_{ab}$ is the traceless operator defined by:
\begin{equation}
    P_{ab}=\partial_a\partial_b-\frac{1}{3}\delta_{ab}\Delta,
\end{equation}
and $,a$ denotes a derivative with respect to $x^a$. In (\ref{decM}), vector and tensor perturbations have the following properties: 
\begin{equation}\label{properties1}
    h^T_{aa}=0,\quad h^T_{ab,a}=0,\quad a_{aa}^T=0, \quad a^T_{ab,a}=0,\quad l_{a,a}=0,\quad  a_{a,a}=0,\quad p_{a,a}=0,\quad b_{a,a}=0. 
\end{equation}
In addition to the perturbations of the canonical fields, we should also perturb the Lagrange multipliers: 
\begin{equation}
    \tilde{N}=1+\delta N,\qquad \lambda^i=\delta \lambda^{Ti}+\partial^i\lambda,\qquad N^a=N^{Ta}+\partial^a\beta, 
\end{equation}
where $\delta \lambda^{Ti}_{,i}=0$ and $N^{Ta}_{,a}=0$. 
According to the above decomposition we thus have 9 scalars, 6 vectors which are all divergenceless ($\partial_a X_a=0$), and two tensors, which are divergenceless and traceless ($X_{aa}^T=0$, $\partial_aX_{ab}=0$). 

While the following analysis can also be extended beyond the linearized order, for simplicity, we will restrict our analysis to the linearized equations of motion.  This corresponds to the second-order expansion of the action in terms of the perturbations, for which the above decomposition is highly suitable, as scalar, vector and tensor modes decouple from each other, allowing us to study them separately.

\subsubsection{The scalar perturbations}

The Lagrangian density for the scalar modes is given by: 
\begin{equation}
    \begin{split}
         \mathcal{L}_S&=2i \psi \Delta\dot\mu-\frac{i}{3}l \dot{\nu}+\frac{1}{3}\left(-2  \Delta  \chi -4 l -6\delta N-6i\lambda+3  \mu \right) \Delta  \mu+\frac{\left(2  \Delta^{2} \sigma -2  \Delta  \nu \right) \psi}{3}\\
         &+\frac{\left( \Delta \sigma\right)^{2}}{3}-\frac{\nu^{2}}{3}-\frac{2i \Delta  \chi  \Delta\dot{\sigma}}{3}+\left( \frac{2i}{3} \Delta^{2} \chi +\frac{i}{3} \Delta  l \right) \lambda    +\left(-\frac{2i}{3} \Delta  \nu +\frac{2i}{3} \Delta^{2} \sigma \right) \beta.
    \end{split}
\end{equation}
One possible way to study the above theory is to directly apply the reality conditions. However, here we will follow a different approach and first solve all of the constraints of the theory. In particular, 
we can notice that $\delta N$ is a Lagrange multiplier. By varying the action with respect to it,  we find the corresponding constraint:
\begin{equation}
    \Delta\mu=0,
\end{equation}
which is solved by setting\footnote{Throughout this work, we will assume that fields decay at infinity.} $\mu=0$. We can also notice that $\beta$ is also not a propagating field. Therefore, we will also find its constraint, solve it, and substitute the solution back into the action. In particular, by varying the action with respect to $\beta$, we find: 
\begin{equation}
    \Delta^2\sigma=\Delta\nu. 
\end{equation}
By substituting $\nu=\Delta\sigma$ into the action, we further find that not all fields are propagating. In particular, $\lambda$ remains a Lagrange multiplier, and gives rise to the constraint: 
\begin{equation}
    \Delta l=-2\Delta^2\chi. 
\end{equation}
By substituting the above constraints into the Lagrangian density, we find that all of the scalars cancel, leading us to:
\begin{equation}
    \mathcal{L}_S=0. 
\end{equation}
Therefore, in flat spacetime, there are no propagating scalar modes in the above theory.

\subsubsection{The vector perturbations}

The Lagrangian density for the vector perturbations is given by the following expression: 
\begin{equation}
    \begin{split}
        \mathcal{L}_V&=2i(l_i\Delta \dot{a}_i+p_i\Delta \dot{b}_i)-a_i\Delta a_i+b_i\Delta b_i +\varepsilon_{ibk}(l_i+p_i)\Delta(a_{b,k}-b_{b,k})\\
        &-i\delta \lambda_i^T(\Delta(l_i+p_i)+2\varepsilon_{ijk}b_{j,k})-iN^{Ta}\Delta (a_a-b_a)
    \end{split}
\end{equation}
We can see that the vector modes obey two constraints that arise by varying the action with respect to $N_i^T$ and $\delta\lambda_i^T$, respectively:
\begin{equation}
    a_i=b_i\qquad \text{and}\qquad \Delta l_i=-\Delta p_i - 2\varepsilon_{ijk} b_{j,k}
\end{equation}
By substituting these expressions back into the action and integrating several times by parts, we find that all of the modes cancel up to total derivatives, resulting in a vanishing Lagrangian density:
\begin{equation}
    \mathcal{L}_V=0.
\end{equation}
Therefore, similarly to the case with the scalar modes, the theory also does not contain any propagating vector modes.  

\subsubsection{The tensor perturbations}

So far we have seen that the theory propagates neither scalar nor vector modes in flat spacetime. However, it should be stressed that to get to this conclusion we did not have to apply the reality conditions. Rather, the absence of propagating degrees of freedom in these sectors occurs due to the constraint structure of the theory itself. 

Let us now see how this will change when tensor modes are taken into account. Their corresponding Lagrangian density at quadratic order is given by: 
\begin{equation}
    \mathcal{L}_T=-ih_{ai}^T\dot{a}_{ai}^T+\frac{1}{2}a_{ai}^Ta_{ai}^T+\varepsilon_{ibk}h_{ai}^T\partial_b a_{ak}^T
\end{equation}
We can notice that $a_{ai}^T$ is not a propagating field. By varying the action with respect to it, we find the following constraint:
\begin{equation}
    a_{ai}^T=-i\dot{h}_{ai}^T-\varepsilon_{ibk}\partial_b h_{ak}^T. 
\end{equation}
By expressing $a_{ai}^T$ in terms of the remaining tensor field, and substituting this solution into the action, the above Lagrangian density becomes: 
\begin{equation}\label{Lagrt_M}
    \mathcal{L}_T=\frac{1}{2}\left(\dot{h}_{ai}^T\dot{h}_{ai}^T-\partial_kh_{ai}^T\partial_kh_{ai}^T\right). 
\end{equation}
Since the tensor modes are complex, clearly we have a theory of four degrees of freedom. To see the effect of complexifying the theory, we can decompose these modes into real and imaginary parts:  
\begin{equation}
    h_{ai}^T=r_{ai}^T+is_{ai}^T,
\end{equation}
where $r_{ai}^T$ and $s_{ai}^T$ are real. Then, the (\ref{Lagrt_M}) becomes:
\begin{equation}
    \mathcal{L}_T=-\frac{1}{2}\partial_{\mu}r_{ai}^T\partial^{\mu}r_{ai}^T+\frac{1}{2}\partial_{\mu}s_{ai}^T\partial^{\mu}s_{ai}^T-i\partial_{\mu}r_{ai}^T\partial^{\mu}s_{ai}^T. 
\end{equation}
Due to the relative sign, we can conclude that the modes $s_{ai}^T$ describe ghost degrees of freedom, which becomes an issue as soon as one considers the non-linear interactions or coupling to matter. 

Tracing back $h_{ai}^T$ to the original canonical variables, we can notice that it arises from the densitized triad $E_i^a$. Therefore, to keep the action real, the only condition that one needs to impose is that $E_i^a$ is real, which sets the imaginary part of the tensor perturbations to zero. As a result, the theory describes healthy and real tensor modes:  
\begin{equation}
    \mathcal{L}_T=-\frac{1}{2}\partial_{\mu}r_{ai}^T\partial^{\mu}r_{ai}^T
\end{equation}

It is worth noting that, in spirit, the application of the reality conditions is similar to imposing Neumann and Alternative boundary conditions on the metric tensor, which are used to remove the ghost degrees of freedom in conformal gravity \cite{Maldacena:2011mk, Anastasiou:2016jix,Anastasiou:2020mik, Hell:2023rbf}. 

\subsubsection{A note on the Lorentz invariance}
It should be noted that written as in (\ref{actionLambda}), the theory is not manifestly Lorentz covariant. However, this does not imply that the Lorentz invariance is lost, even after imposing the reality conditions. The easiest way to see this is by noting that the theory can be  written as \cite{Samuel:1987td, Jacobson:1988yy, Jacobson:1987yw }:
\begin{equation}\label{mcv}
    S=\frac{1}{2i}\int d^4x B_i^{\mu\nu}F^{i}_{\mu\nu}, 
\end{equation}
where $B_i^{\mu\nu}$ and $F^{i}_{\mu\nu}$ are antisymmetric in the two indicees $\mu$ and $\nu$. In the time gauge, where $e_0^0=N$, $e_a^0=0$, $e_0^i=N^be_b^i$, and thus $E_i^a=\sqrt{h}e^a_i$, they are given by:
\begin{equation}
    B^{0a}_i=E^a_i,\qquad B^{ab}_i=N^bE^a_i-N^aE_i^b-i\tilde{N}\varepsilon_{ijk}E^a_jE^b_k, 
\end{equation}
and
\begin{equation}
    F^i_{\mu\nu}=\partial_{\mu}A_{\nu}-\partial_{\nu}A_{\mu}+\epsilon^{ijk}A_{\mu}^jA_{\nu}^k, \qquad \text{where}\qquad A_{\mu}^i=(\lambda^i, A^i_a).
\end{equation}
Under Lorentz transformations
\begin{equation}
    \tilde{x}^{\mu}=\Lambda^{\mu}_{\;\;\nu}x^{\nu},
\end{equation}
the above quantities transform as \cite{Matschull:1995ww}:
\begin{equation}
    \begin{split}
        &\tilde{e}^{I}_{\mu}(\tilde{x})=(\Lambda^{-1})^{\nu}_{\;\;\mu}e^{I}_{\nu}(x),\qquad\tilde{A}^{i}_{\mu}(\tilde{x})=(\Lambda^{-1})^{\nu}_{\;\;\mu}A^{i}_{\nu}(x)\\&\tilde{B}^{\mu\nu}=\Lambda^{\mu}_{\;\;\alpha}\Lambda^{\nu}_{\;\;\beta}B^{\alpha\beta},\qquad \text{and}\qquad \tilde{F}_{\mu\nu}^i=(\Lambda^{-1})^{\alpha}_{\;\;\mu}(\Lambda^{-1})^{\beta}_{\;\;\nu}F_{\alpha\beta}^i. 
    \end{split}
\end{equation}
Using these transformations, one can easily show that the action (\ref{mcv}) is Lorentz invariant.

One could nevertheless wonder if the action expressed only in terms of the tensor modes after the reality conditions are imposed is still Lorentz invariant\footnote{See eg. \cite{Jaccard:2012ut} for a similar discussion in massive gravity.}. 
Under infinitesimal Lorentz boosts,
\begin{equation}
x^{\mu}\to\tilde{x}^{\mu}=\Lambda^{\mu}_{\;\;\nu}x^{\nu},\qquad \Lambda^{\mu}_{\;\;\nu}=\delta^{\mu}_{\nu}+w^{\mu}_{\;\;\nu},
\end{equation}
where $w^{\mu}_{\;\;\nu}$ is antisymmetric in its two indices  and whose the rotation part set to zero $w_{ij}=0$, triad and densitized triad transform as: 
\begin{equation}
    \tilde{e}^i_a=e^i_a+w_{0a}N^be_b^i, \qquad \text{and} \qquad \tilde{E}^a_i=E^a_i-w_{0b}N^aE_i^b+w_{0b}N^bE_i^a. 
\end{equation}
From here it follows:
\begin{equation}\label{transinf}
    \tilde{l}_{ai}=l_{ai}+\delta_{ai}w_{0b}N_b-\frac{1}{2}\left(w_{0i}N_a+w_{0a}N_i\right),
\end{equation}
to the first order in perturbations. Therefore, now we can see the main issue -- the transverse-traceless component is just one part of $l_{ai}$ given by the projector: 
\begin{equation}
    h_{ai}^T=P_{aibj}^Tl_{bj},
\end{equation}
where
\begin{equation}
    P_{aibj}^T=\frac{1}{2}\left(P_{ai}^TP_{bj}^T+P_{aj}^TP_{bi}^T-P_{ab}^TP_{ji}^T\right),\qquad\text{and}\qquad P_{ai}^T=\delta_{ai}-\frac{\partial_a\partial_i}{\Delta}, 
\end{equation}
in addition to the scalar and vector modes. From here it is clear that all these modes mix under the Lorenz transformations. However, one can always make a Lorentz transformation to another frame, and there analyze the constraints. Since the full theory is invariant under Lorentz transformations, this guarantees to us that the scalar and vector modes in the new frame should still be set to zero due to their constraints.
Finally, since (\ref{transinf}) does not mix real and complex parts the theory will be Lorentz invariant even after the reality conditions are imposed.

\subsection{The de Sitter spacetime}\label{decds}

In the previous subsection we studied the perturbations around the Minkowski spacetime by rewriting the action in terms of its propagating modes. This approach has led us to a new view on the reality conditions: while the standard approach imposes two sets of reality conditions for $E_i^a$ and $A_a^i$ given in (\ref{relcond}) by hand, we have found that only one set -- the reality of the densitized triad -- is sufficient. Nevertheless, one might wonder whether Minkowski spacetime is simply a special case where this effect takes place. To investigate this a step further, in this subsection we will also consider perturbations around the de Sitter background, and demonstrate that only a single set of reality conditions is again necessary. 

To date, perturbation theory around the Sitter spacetime has been studied in several works \cite{Freidel:2003pu, Magueijo:2010ba, Alexander:2025qrq}, aiming to address the normalizability of the Kodama state and the possible presence of negative norm states \cite{Smolin:2002sz, Witten:2003mb}. In all of these cases, both reality conditions were always imposed at the same time. 

Let us now revisit this analysis by writing the theory in terms of its propagating modes. Since we are interested in the de Sitter background, we will consider Ashtekar's self-dual action (\ref{actionLambda}) with a non-vanishing cosmological constant. In contrast to Minkowski spacetime, in this case $E^a_i$ and $A_a^i$ both take non-trivial background values. To find them, we will assume the following ansatz:
\begin{equation}
    \Tilde{N}=\Tilde{N}(t), \qquad E_i^a=a(t)^2\delta^a_i,\qquad A_a^i=b(t)\delta^i_a,\qquad \lambda^i=0, \qquad \text{and}\qquad N^a=0, 
\end{equation}
and substitute it into the action. By varying the action with respect to the densitized lapse, and subsequently setting it to $\Tilde{N}=a^{-3}$ in all of the expressions, we find the Hamiltonian constraint:
\begin{equation}\label{leq}
    a^6\Lambda  +3a^4b^2=0.
\end{equation}
By varying with respect to $a$ we find:
\begin{equation}\label{eqa}
    6\Lambda a^2 + 12b^2 + 6i\dot{b}a=0
\end{equation}
and by varying with respect to $b$ we obtain: 
\begin{equation}\label{eqb}
  6a(i\dot{a} - b)=0. 
\end{equation}
One can easily see that the solution of these equations is the de Sitter Universe for which $a$ and $b$ take the following values:
\begin{equation}
    a(t)=a_0 e^{Ht},\qquad\text{and}\qquad  b(t)=iH a(t),
\end{equation}
where $H=\sqrt{\frac{\Lambda}{3}}$. 
As the next step, let us perturb around the background values of the canonical variables:
\begin{equation}\label{pert1}
    E^a_i=  \prescript{(0)}{}{E}_i^{a}+\delta E^a_i\qquad \text{and}\qquad A_a^i=
      \prescript{(0)}{}{A}_a^{i}+\delta A_a^i
\end{equation}
where $\prescript{(0)}{}{E}_i^{a}$ and $\prescript{(0)}{}{A}_a^{i}$ are the corresponding background values for the de Sitter Universe, and 
$\delta E^a_i$ and $\delta A_a^i$ are the perturbations. Similarly to the previous section, we will decompose the perturbations into symmetric and antisymmetric parts: 
\begin{equation}\label{pert2}
    \delta E^a_i\equiv l_{ai}+p_{ai},\qquad  \text{and}\qquad \delta A_a^i\equiv a_{ai}+b_{ai},
\end{equation}
with $l_{ai}, a_{ai}$ being symmetric and  $p_{ai}, b_{ai}$ antisymmetric. We then further decompose these as:
\begin{equation}
  \begin{split}
      l_{ab}&=P_{ab}\chi+\frac{1}{3}\delta_{ab}l+l_{b,a}+l_{a,b}+h_{ab}^T\\
      p_{ab}&=p_{b,a}-p_{a,b}+\varepsilon_{abc}\psi_{,c}\\
      a_{ab}&=P_{ab}\sigma+\frac{1}{3}\delta_{ab}\nu+a_{a,b}+a_{b,a}+a_{ab}^T\\
      b_{ab}&=b_{b,a}-b_{a,b}+\varepsilon_{abc}\mu_{,c},
  \end{split}
\end{equation}
where the vectors and tensors satisfy (\ref{properties1}). 
In addition, we will also perturb the Lagrange multipliers:
\begin{equation}
    \tilde{N}=\frac{1}{a^3}+\delta N\qquad \lambda^i=\delta \lambda^{Ti}+\partial^i\lambda,\qquad N^a=N^{Ta}+\partial^a\beta,
\end{equation}
where $N^{Ta}$ and $\lambda^{iT}$ are divergenceless. Let us now study the the quadratic action for the perturbations.

\subsubsection{The scalar and vector perturbations}\label{vecsubsub}
By expanding the action up to second order in scalar perturbations, performing several integrations by parts to simplify the expressions, and substituting the background equations of motion, we obtain the following Lagrangian density: 
\begin{equation}
    \begin{split}
        \mathcal{L}_S&=\frac{1}{9 a}\left[-6 \left(\left(-i \Delta\mu+\Delta\lambda a\right) \psi+i \delta Na^{5} \nu+\Delta\beta a^{3} \mu+\frac{i \Delta\chi\Delta\sigma}{3}+\frac{2 \,i l \nu }{3}\right) a \sqrt{3}\, \sqrt{\Lambda}\right.\\&\left.+6 \psi \left(i \Delta\beta a^{3} \Lambda +3 \,i a \Delta\dot{\mu}-\Delta\nu+\Delta^2\sigma\right)-2 \Lambda l^2-3 l \left(\delta N\Lambda a^{5}+i \dot{\nu} a+4 \Delta\mu\right) \right.\\&\left. +2 \Lambda (\Delta\chi)^{2}-6 \Delta\chi \left(i \Delta\dot{\sigma} a+\Delta\mu\right)  -18 a^{5} \Delta\mu \delta N-3 a^{2} \nu^{2}+3 a^{2} \Delta\sigma)^{2}\right.\\&\left.-6 \,i a^{3} \left(\nu -\Delta\sigma \right) \Delta\beta  -18 \,i a^{3} \Delta\lambda \mu+3 \,i \left(2 \Delta^2\chi+\Delta l\right) a \lambda+9 a^{2} \mu\Delta\mu+6 \Lambda \psi\Delta\psi\right].
    \end{split}
\end{equation}
From the above expression we see that there are three constraints corresponding to the variations of the action with respect to 
 $\delta N$, $\lambda$ and $\beta$. After performing several integrations by parts, and varying the action with respect to $\delta N$, we find the first constraint, which we will solve for $l$, and substitute back into the action. As the next step, we find the constraint obtained by varying the action with respect to $\lambda$, and solve if for $\psi$. By substituting this expression back into the action, and  varying the resulting action with respect to $\beta$, we find the third constraint. We solve it by expressing $\chi$ in terms of the other fields, and substitute this solution back into the action. This makes the action a function of three fields, $\nu, \mu$ and $\sigma$. However, be performing several integrations by parts, we find that all of these terms cancel and resulting in a vanishing expression: 
 \begin{equation}
     \mathcal{L}_S=0. 
 \end{equation}
 Therefore, similarly to the Minkowski spacetime, the theory has no propagating scalar modes if the background corresponds to the de Sitter Universe. 

In order to find the Lagrangian density for the vector perturbations, we expand the action up to quadratic order in perturbations. By studying this expression, one can notice that $N^{Ta}$ and $\delta\lambda_i^T$ are constrained. We first find the constraint for $N^{Ta}$ by varying the action with respect to it, and solve it for $b_b$.  By substituting the resulting expression back into the action, one can confirm that $\delta\lambda_i^T$ remains a Lagrange multiplier. We find the corresponding constraint by varying the action with respect to it, and solve it by expressing $a_i$ in terms of the remaining fields. Substituting this expression back into the action and integrating by parts, we arrive at an expression for the remaining vector modes $l_i$ and $p_i$, with no time derivatives occurring in any of the expressions. After finding their constraints, solving them, and substituting the solutions back into the action, we find:
\begin{equation}
    \mathcal{L}_V=0, 
\end{equation}
implying that there are no propagating vector modes.

\subsubsection{The tensor perturbations}
Finally, let us consider the tensor perturbations. 
By expanding the action up to second order in perturbations and substituting the background equations of motion, we find the following Lagrangian density for the tensor modes: 
\begin{equation}
     \mathcal{L}_T=-ih_{ai}^T\dot{a}_{ai}^T-iHh_{ai}^Ta_{ai}^T+\frac{a}{2} a_{ai}^Ta_{ai}^T-\frac{1}{a}\varepsilon_{ajk}h_{jb}^Ta_{kb,a}^T+\frac{H^2}{a}h_{ij}^T h_{ij}^T. 
\end{equation}
Similarly to the flat spacetime, we can notice that $a_{ai}^T$ is again not propagating. By varying the action with respect to it, we find:
\begin{equation}
    i\dot{h}_{bk}^T-iHh_{bk}^T+aa_{bk}^T+\frac{1}{a}\varepsilon_{ajk}\partial_a h_{jb}^T=0. 
\end{equation}
By solving this equation for $a_{bk}^T$, and substituting the resulting expression back into the action, we find: 
\begin{equation}
   \mathcal{L}_T=\frac{1}{2a} \dot{h}_{ai}^T\dot{h}_{ai}^T-\frac{1}{2a^3}\partial_kh_{ai}^T\partial_kh_{ai}^T+\frac{H^2}{a}h_{ai}^Th_{ai}^T. 
\end{equation}
Clearly, we again arrive at a similar result: the above action describes two types of tensor modes, and thus four degrees of freedom in total, among which two correspond to real, and two to the imaginary part of the tensor perturbations.  Therefore, 
to make the action real, one only needs to impose the reality of $E^a_i$, which sets the imaginary part of $h_{ai}^T$ to zero. After imposing this condition, the  linearized action matches with the result of General Relativity. 

It should be noted that imposing the reality of $h_{ai}^T$ automatically leads to the second reality condition in (\ref{relcond}) being satisfied. 
The same also holds at the background level. Requirement that the scale factor $a$ is real implies that $b$ will be imaginary, and thus both reality conditions will be satisfied.

\section{External scalar field and the reality conditions }\label{scalar field coupling}

In the previous section we have considered the self-dual action in the absence of external matter. However, it is natural to ask whether our findings on the sufficient reality conditions will change when the latter is present in the theory.  To investigate this let us consider the self dual action together with a scalar field with a potential, which is given by \cite{Alexander:2003wb} :
\begin{equation}\label{actionScalar}
       \begin{split}
           S[E^a_i, A_a^i, \phi, \pi]&=\frac{1}{i}\int d^4x\left[E_i^a\dot{A}^i_a+i\pi_{\phi}\dot{\phi}-\frac{i\Tilde{N}}{2}\left(\varepsilon^{ijk}E_i^aE_j^bF_{kab}+\pi_{\phi}^2+E_i^aE_i^b\partial_a\phi\partial_b\phi\right.\right.\\&\left.\left.
           +\frac{1}{3}\varepsilon^{ijk}\varepsilon_{abc}E_i^aE_j^bE^c_kV(\phi)\right)+\lambda^iD_aE^a_i+N^aE_i^bF^i_{ba}-iN^a\pi_{\phi} \partial_a\phi\right].
       \end{split}
\end{equation}
In the above expression, $\pi_{\phi}$ and $\phi$ are the canonical variables related to the scalar field. 
Let us first find the background equations of motion. We will assume the following ansatz 
\begin{equation}
    \Tilde{N}=\Tilde{N}(t), \qquad E_i^a=a(t)^2\delta^a_i,\qquad A_a^i=b(t)\delta^i_a,\qquad\pi_{\phi}=\pi_{\phi}(t),\qquad \phi=\phi(t),
\end{equation}
which we will then substitute into the action (\ref{actionScalar}). Since we are focusing on homogeneous and isotropic background, we have additionally set $\lambda^i=0$ and $N^a=0$. By varying the action with respect to the $\tilde{N}$ and setting it to $\tilde{N}=a^{-3}$ in all of the subsequent expressions, we find the Hamiltonian constraint: 
\begin{equation}
    Va^6 + 3a^4b^2 + \frac{\pi_{\phi}^2}{2}=0. 
\end{equation}
By varying the action with respect to $a$, $b$, $\phi$ and $\pi_{\phi}$ respectively, we find:
\begin{equation}
    a^2V +2b^2 +ia\dot{b}=0,\qquad  i\dot{a} - b=0, \qquad    a^3V' + \dot{\pi}_{\phi}=0,\qquad \dot\phi - \frac{\pi_{\phi}}{a^3}=0,
\end{equation}
where prime denotes the derivative with respect to the scalar field $\phi$.

Throughout the following analysis, we will always assume that the background equations of motion hold. However, we will not focus on any particular solution, but instead consider the background equations of motion in full generality. To do this, we will solve the background equations of motion for the following variables, and always substitute these expressions into the action:
\begin{equation}\label{bcgscalar}
    \dot{a} = 
-i b, \qquad
\dot{b} = 
\frac{-\frac{i}{2} \left(2 a^{4} b^{2}+\pi_{\phi}^{2}\right)}{a^{5}}
, \qquad\dot{\pi}_{\phi} = 
-V' a^{3}
,\qquad \dot{\phi} = 
\frac{\pi_{\phi}}{a^{3}}, \qquad
V = 
\frac{-6 a^{4} b^{2}-\pi_{\phi}^{2}}{2 a^{6}}
\end{equation}

To analyze the scalar, vector and tensor perturbations, we will decompose the fields according to the decomposition outlined in subsection \ref{decds}. In addition, we will decompose the scalar field and the conjugated momentum as:
\begin{equation}
    \phi=\prescript{(0)}{}{\phi}+\delta\phi\qquad\text{and}\qquad \pi_{\phi}=\prescript{(0)}{}{\pi}_{\phi}+\delta\pi. 
\end{equation}
where $\prescript{(0)}{}{\phi}$ and $\prescript{(0)}{}{\pi}_{\phi}$ are the background values that satisfy (\ref{bcgscalar}).

\subsection{The scalar perturbations}\label{scp3}

By expanding the action up to second order in perturbations, we can notice that scalar, vector and tensor perturbations decouple from each other, allowing us to study them separately. First, we will consider the scalar modes. Their corresponding Lagrangian density, which we have further simplified by using the background equations of motion and performing several integrations by parts, is given by: 
\begin{equation}\label{31eqscalar}
\begin{split}
   \mathcal{L}_S&= \left(-a^{2} \left(a^{2} V+2 b^{2}\right) l-V' \delta\phi a^{6}-2 a^{4} b \nu-2 \Delta\mu a^{4}-\prescript{(0)}{}{\pi}_{\phi} \delta\pi\right) \delta N\\& -\left(-\frac{2 \,i a^{2} \Delta\sigma}{3}-\prescript{(0)}{}{\pi}_{\phi} \delta\phi+2 \,i b^{2} \delta\psi-2 \,i a^{2} \left(b \mu-\frac{\nu}{3}\right)\right) \Delta\beta+\frac{\left(-a^{2} V-b^{2}\right) l^{2}}{3 a^{3}}\\&
   -\frac{i \left(2 \Delta\chi+6 \psi b-6 \mu a^{2}+l\right) \Delta\lambda}{3}
   +\frac{2}{3a} \left(i \Delta\dot{\sigma} a+b \Delta\sigma+\Delta\mu\right) \Delta\chi\\&+\frac{\left(-3 V' a^{2} \delta\phi-i \dot{\nu} a-4 b \nu-4 \Delta\mu\right) l}{3 a}
   -\frac{1}{6 a^{3}}\left(-6 a^{2} V-6 b^{2}\right) \psi\Delta\psi\\&-\frac{1}{6 a^{3}}\left[12 a^{2} \left(i \dot{\mu} a+b \mu-\frac{\nu}{3}+\frac{\Delta\sigma}{3}\right) \Delta\psi   +\left(2 a^{2} V+2 b^{2}\right) (\Delta\chi)^{2}
   \right.\\&\left.
   -3 V''\delta\phi^{2} a^{6}+6 a^{4} \mu\Delta\mu+3 a^{4} \delta\phi\Delta\delta\phi+2 a^{4} \Delta\sigma^{2}-2 a^{4} \nu^{2}+6 \delta\pi \dot{\delta\phi} a^{3}-3 \delta\pi^{2}\right]
   \end{split}
\end{equation}
We can notice that even though the number of scalar perturbations is very large, not all fields are propagating. We first find the constraint for $\delta N$ by varying the action with respect to it, and solve it for $l$. By substituting this solution back into the action, we find that $\delta N$ drops out. We then vary the action with respect to $\beta$, and solve its constraint for $\nu$. Substituting the solution back into the action for $\nu$ then also removes $\beta$. We then further vary the action with respect to $\lambda$, solve the corresponding constraint with respect to $\sigma$, and substitute the solution back into the action. This leaves the action to be a function of five more scalar perturbations, $\chi, \mu, \psi, \delta\phi, \delta\pi$, which contain further constraints. In particular, after several integration by parts, we find that $\delta\pi$ does not propagate. By varying the action with respect to it, we find its constraint, which we then use to express $\delta\pi$ in terms of the other modes. We then substitute: 
\begin{equation}
    \delta \phi=\delta \phi_2  - \frac{i\prescript{(0)}{}{\pi}_{\phi}}{a^4}\psi  + \frac{i\prescript{(0)}{}{\pi}_{\phi}}{a^2b} \mu 
\end{equation}
After performing several integrations by parts, we find that $\mu$, $\chi$ and $\psi$ drop out from the action, leaving us with the Lagrangian density in terms of the single scalar mode: 
\begin{equation}
    \mathcal{L}_{S}=\frac{a^3}{2}\left(\dot{\delta\phi_2}\right)^2-\frac{a}{2}k^2\delta\phi_2^2-\frac{c(t)}{2}\delta\phi_2^2,
\end{equation}
where 
\begin{equation}
    c(t)=\frac{2 b^{2} a^{10} V''+4 \,i a^{8} b \prescript{(0)}{}{\pi}_{\phi} V'+6 \prescript{(0)}{}{\pi}_{\phi}^{2} a^{4} b^{2}+\prescript{(0)}{}{\pi}_{\phi}^{4}}{2 a^{7} b^{2}}.
\end{equation}
By defining 
\begin{equation}
    \delta \phi_2=\frac{u}{a}, 
\end{equation}
and expressing time in terms of the conformal time $\eta$ through $dt=ad\eta$, 
the equation of motion for the scalar field takes the form analogous to the Mukhanov-Sasaki equation \cite{Mukhanov:1985rz, Sasaki:1986hm}:
\begin{equation}
    \partial_{\eta}^2u+\left(k^2+\frac{c(t)}{a}-\frac{ \partial_{\eta}^2a}{a}\right)u=0,
\end{equation}
which takes exactly the same form by defining $z=\frac{a\dot{\phi}}{H}$ and using the background equations of motion:
\begin{equation}
    \partial_{\eta}^2u+\left(k^2-\frac{ \partial_{\eta}^2z}{z}\right)u=0. 
\end{equation}
Since we have started with a scalar field that is initially complex, the above equation contains both real and imaginary parts, each giving rise to one degree of freedom. Moreover, we can also notice that since $\mu$, $\chi$ and $\psi$ trivially vanish from the action in the last step, they can be set to zero without any loss of generality. This makes the variable $u$, and hence $\delta \phi_2$ directly related to the original perturbation of the scalar field. Thus, we find a natural reality condition: by requiring that the scalar field $\phi$ is real, one can find a real action for the propagating scalar mode despite the original coupling to the gravitational potentials.

\subsection{The vector perturbations }

Let us next consider the vector modes. Even though the spacetime background now takes a more complicated form than the de Sitter or Minkowski spacetime, the vector modes behave similarly to the previous cases. In particular, by expanding the action up to second order in vector perturbations and substituting the background equations of motion, one finds an action in terms of the variables $l_a$, $p_a$, $a_a$, $b_a$, $\delta \lambda^{Ti}$. 

In order to express the action in terms of its propagating modes, we first find the constraint for $\delta \lambda^{Ti}$. We then solve this constraint for $b_a$, and substitute the solution back into the action. We repeat the procedure also for the constraint corresponding to $N^{Ta}$, which we solve for $a_i$, and substitute back into the action. Similarly to the case with de Sitter background, after several integrations by parts, one can notice that 
all terms with time-derivatives vanish from the action, resulting only in constrained fields. As a result, by finding the constraint for $p_a$, solving it, and substituting back into the action, one finds that all terms cancel, leading us to:
\begin{equation}
    \mathcal{L}_V=0. 
\end{equation}
Hence, there are no propagating vector modes in the presence of a scalar field.

Naturally, one could expect that vector modes should propagate if one adds a vector field to the action, such as an action for electromagnetism. Then, similarly to the scalar perturbations, one would arrive at the condition that this external source should be real to make the resulting theory real. Another possibility to source the vector modes is to include non-minimal couplings for the fields. However, this ultimately modifies gravity and thus presents a significant departure from the complexified self-dual action. For such cases, we will provide a recipe to find the sufficient number of reality conditions in Section \ref{SecIV}.

\subsection{The tensor perturbations}

Finally, let us study the tensor modes. By expanding the action up to second order in perturbations, and substituting the background equations of motion we find an action in terms of two types of tensor modes:  $a_{ai}^T$  and $h_{ai}^T$. Since $a_{ai}^T$ is not propagating, we find its corresponding constraint by varying the action with respect to it, solve it for  $a_{ai}^T$ and substitute back into the action. This leads us to the following expression: 
\begin{equation}
   \mathcal{L}_T=\frac{1}{2a} \dot{h}_{ai}^T\dot{h}_{ai}^T-\frac{1}{2a^3}\partial_kh_{ai}^T\partial_kh_{ai}^T-\frac{2a^4b^2-\prescript{(0)}{}{\pi}_{\phi}^2}{2a^7} h_{ai}^Th_{ai}^T. 
\end{equation}
Since $h_{ai}^T$ is complex, this leads us to four degrees of freedom, with two corresponding to the real, and two to its imaginary parts. Therefore, to make the action for the tensor modes real, it is sufficient to set the imaginary part to zero, or, equivalently, to require that the densitized triad $E^a_i$ is real.

\section{The path for the sufficient set of  reality conditions}\label{SecIV}

So far, we have studied the minimal number of reality conditions that one would need to impose to make the Ashtekar's self-dual action real. By studying the action directly in terms of its propagating modes, we have found that one only needs to impose the reality of the densitized triad and the reality of the external fields that contribute to the background evolution. This set is smaller than the original reality conditions, which also involve the condition on the gauge field $A_i^a$. In this section, we will further discuss the uniqueness of this choice, and provide a general prescription to make theories real once one departs from the original self-dual formulation. 

\subsection{Uniqueness of the choice}\label{ucc}

Let us first address the uniqueness of the choice for the set of the reality conditions. This is especially relevant once one considers scalar perturbations. In particular, the procedure to express the action in terms of the propagating scalar modes is not unique. If the external matter contributes to the background evolution, its perturbations mix also with the metric perturbations. As we have seen in the example of the scalar field in the Section \ref{scalar field coupling}, on the way to express the action in terms of its propagating modes, one then has to find and solve several constraints, and substitute them back into the action.  
However, while every path to resolve the constraints will lead to the same number of propagating modes, this choice is not unique, and hence it is important from perspective finding the minimal set of reality conditions. 

Let us demonstrate this on an example of scalar perturbations in the self-dual theory with a scalar field with a potential which we have studied in Section \ref{scalar field coupling}. The Lagrangian density for the scalar perturbations is given in (\ref{31eqscalar}). Similarly to the previous case, let us find the constraint for $\delta N$, and solve it for $l$. After that, we find the constraint for $\beta$. However, instead of solving it for $\nu$, we can solve it for $\mu$. We then further vary the action with respect to $\lambda$, and solve the constraint for $\sigma$, leaving us with five scalar perturbations, $\chi, \nu, \psi, \delta\phi$ and $\delta\pi$. Integrating by parts, and performing the substitution: 
\begin{equation}
    \nu=\nu_2-\frac{1}{a^2}\Delta(b\chi+\psi)-\frac{i}{2a^2\prescript{(0)}{}{\pi}_{\phi}}(-2a^4\Delta+6a^4b^2+3\prescript{(0)}{}{\pi}_{\phi}^2)\delta\phi
\end{equation}
By further performing several integrations by parts, we find out that all the other modes drop out from the action, and the only one that remains is $\nu_2$ and has the form:
\begin{equation}
    \mathcal{L}_S=-f_1(t)\dot{\nu}_2^2-f_2(t)\partial_i\nu_2\partial_i\nu_2, 
\end{equation}
where $f_1$ is a real function of time, while $f_2$ has both real and imaginary part.  

Therefore, requiring the reality of the densitized triad or the external scalar field will clearly not contribute to making the action real in this case, as modes associated with these fields already drop out of the action. Instead, one can impose the reality condition for the other canonical variable:
\begin{equation}\label{secrelcond}
    A^i_a+\Bar{A}^i_a=2\Gamma^i_a.
\end{equation}

This condition sets the real part of $\nu_2$ to be a non-propagating field, and we can thus remove it from the action. While this is a different choice, it is again minimal, because in this case one does not need to require the reality of $E^a_i$.  

In particular, the same reality condition can be also applied to the tensor modes for this particular theory. By using the reality conditions (\ref{secrelcond}) to eliminate $h_{bk}^T$,  the derivation becomes significantly easier than applying the conditions at the end (although one can verify that the result will be equivalent if one instead applies the reality conditions at the very end). One then arrives to an action in terms of the modes $a_{ai}^T$ which is real, and which describes the gravitational waves.

Therefore, overall, finding the minimal set of the reality conditions is not unique, and can depend on the procedure that one uses to express the theory in terms of the propagating modes. This does not mean, however, that the second set of conditions is forgotten. As argued in Section  (\ref{decds}) the reality of the densitized triad let to second set of conditions being automatically satisfied. However, the overall set that one needs to impose is smaller than what is imposed by hand in the general procedure.

\subsection{Beyond the self-dual theory}

In Sections \ref{SecII} and \ref{scalar field coupling} we have primarily focused on the self-dual theory, analyzing it in the free case and in the presence of external sources such as the scalar field with a potential. In these cases, one usually applies two sets of reality conditions on the canonical variables of the theory given in (\ref{relcond}). However, as we have shown, not all conditions have to necessarily be imposed by hand -- if one writes the theory in terms of its propagating modes, the reality of the densitized triad and the external fields such as the scalar field are sufficient. 

Our approach is especially useful if one considers theories beyond 
 Ashtekar's theory, that can be transformed into the self-dual formulation by insertion of a scalar field followed by a suitable conformal transformation. In particular, complex extensions of $f(R)$ gravity follow the same procedure as their real counterparts, and can be rewritten in the Einstein frame, where the theory takes the form of Einstein gravity coupled to the scalar field \cite{Teyssandier:1983zz, Whitt:1984pd, Alvarez-Gaume:2015rwa} (see also \cite{Sotiriou:2008rp, DeFelice:2010aj} for reviews on real $f(R)$ gravity).  

Nevertheless, naturally, one should not expect that imposing $\Bar{E}^a_i=E^a_i$ or $ A^i_a+\Bar{A}^i_a=2\Gamma^i_a$ should guarantee reality of any theory. If one directly modifies the self-dual action one can naturally change the constraints. This was also demonstrated in a related example, \cite{Krasnov:2020zfi} where it was shown that standard reality do not hold if self-dual gravity is polynomially deformed. Moreover, the same also holds for theories evaluated across backgrounds in which the Einstein frame is not well-defined \cite{Hell:2025wha,  Hell:2025lbl,Hell:2026blj, Hell:2026jka}, or for which the Einstein frame does not exist for any background to begin with.  In the following, we will provide a general prescription to study such complexified theories, and arrive at the minimal set of reality conditions.

\subsection{The three steps towards the minimal set of reality conditions}

Let us assume that we start with a complexified theory which is given in terms of its first order action. We will assume that this theory is general and may involve matter that contributes to the background evolution.  To find the minimal set of reality condition that one has to then impose to make the theory real, we provide the following three steps: 

\noindent{\textbf{Step 1: {Identify the canonical fields and the corresponding background}} }

\noindent The first step to identify the building blocks of a theory -- the degrees of freedom -- is to specify the canonical fields of the theory. One then finds the corresponding equations of motion by varying the action with respect to those fields, and determines the background equations of motion, as well as the corresponding solutions. The choice of the solutions depends on the problem that one wishes to study. For example, one can focus on flat spacetime, black hole spacetimes, cosmological solutions, or consider a generic background that satisfies the background equations of motion. 

\noindent{\textbf{Step 2: {Set up the perturbation theory}} }

\noindent Once one makes the choice on the background (specific or a generic case) one should set up the perturbations theory. This can be done by expanding the action up to desired order in perturbations around this background, while simultaneously assuming that the background equations of motion hold at all times. It should be stressed that this can go beyond quadratic order in perturbations, which would correspond to the linearized theory on the level of equations of motion. Moreover, one may decompose the fields depending on the background into irreducible parts. For example, one around flat spacetime, one can decompose the perturbations into scalar, vector and tensor modes, while perturbations around spherically-symmetric black-hole spacetimes require the decomposition according to the parity into even and odd modes. While this is in general not necessary, and will not affect the results, it will significantly simplify the analysis when compared to studying the general components of the canonical fields.

\noindent{\textbf{Step 3: {Write the theory in terms of its propagating modes and apply the reality conditions}}}

\noindent Even though one is studying the complexified theory, one can nevertheless apply the recipes to write the theory in terms of its propagating degrees of freedom by finding the constraints,  resolving them, and substituting the solutions back into the action. Such procedures are outlined in \cite{Faddeev:1988qp} for the first-order action and \cite{Hell:2026blj} for the Lagrangian-based approach\footnote{This procedure can go even up to all orders in perturbation theory. See, e.g., \cite{Hell:2021wzm,Hell:2021oea, Hell:2022wci, Hell:2025mlq
} for explicit examples for massless and massive Yang-Mills theory, and self-interacting Kalb-Ramond and 3-form theories. }. By applying it, one can arrive at the theory expressed only in terms of its propagating degrees of freedom, and apply the reality conditions, such that these modes describe healthy modes\footnote{One can assume that the scalar field in the example \ref{scp3} is imaginary. However, this would lead to a pathological theory.}. 

As a result, by applying this 3-step procedure, one can write the action in terms of the propagating modes, and infer the minimal set of the reality conditions that are sufficient to make the action real. 

In addition to these main three steps, we would like to mention the following subtleties that one should keep in mind: 

\textit{a) The number of degrees of freedom depends on the background.} 

In modified theories of gravity, one can define a number of propagating modes around a general background. However, it may happen that some backgrounds propagate a smaller number of degrees of freedom. In this case, there are two cases that one can encounter depending on a theory: first, the background can be fixed, and no new (propagating) degrees of freedom will appear at any order in the perturbation theory around that background. This does not mean that the perturbation theory breaks down, but is simply a property of a theory itself, which implies that in the limit when a general background goes to this special case, the degrees of freedom that are absent from the special background but present in the general case become strongly coupled. In principle, they should then decouple from the degrees of freedom that are present in the special case, although one needs to verify this on a case-by-case basis. The second possibility is that the degrees of freedom re-emerge at non-linear order already for the special background, although they are again strongly coupled, since they lack a linear kinetic term, however, this is a physically different scenario from the first possibility. 

\textit{b) Metric and external fields can guide the order in which the constraints are resolved. }  

As we have seen in subsection \ref{ucc}, the choice in resolving constraints is not unique. On the one hand, the scalar perturbations can be made real by requiring that the external scalar field is real itself. On the other hand, one can write the theory such that a scalar mode arising from the gauge field $A_i^a$ remains finally in the action, and for this to be real one must assume that the scalar itself is imaginary. One choice also does not imply the second choice. However, both lead to a real action that describes one scalar degree of freedom.  To find the easiest, minimal choice of the reality conditions, at this point we suggest aiming to resolve the constraints for the gauge fields, while keeping quantities directly related to the metric and the external fields intact as much as possible.

\textit{c) Constraints should be possible to resolve, at least perturbatively. }

As pointed out in \cite{Hell:2026blj} it is possible to write down the action in terms of its propagating degrees of freedom if the constraints are holonomic, at least perturbatively. The same is also possible for some classes of non-holonomic constraints. However, when applying the recipes, one should ensure that the constraints are possible to resolve.

Throughout the previous sections of this work we have already shown that this recipe holds for the Ashtekar's self-dual action,  we would like to stress that this prescription also holds for theories that are connected to it, such as Einstein-Cartan, Holst, and Pleba\'nski theories, or even more general, alternative theories of gravity.

\subsection{Quantization}

Finally, let us comment on the quantization. Expressing the action in terms of the propagating variables makes the quantization straightforward. As an example, we can consider de Sitter spacetime in subsection \ref{decds}. There, we have found that at quadratic order in the perturbations only the Lagrangian density for the tensor perturbations remains: 
\begin{equation}
   \mathcal{L}_T=\frac{1}{2a} \dot{h}_{ai}^T\dot{h}_{ai}^T-\frac{1}{2a^3}\partial_kh_{ai}^T\partial_kh_{ai}^T+\frac{H^2}{2a}h_{ai}^Th_{ai}^T. 
\end{equation}
From here, we can easily quantize the theory.  One first defines the corresponding conjugated momenta
\begin{equation}
    p_{ai}=\frac{1}{a}\dot{h}_{ai}^T. 
\end{equation}
Then, one promotes these canonical variables into operators, and postulates the equal-time  commutation relations: 
\begin{equation}
    \left[\hat{h}_{ai}(t,\Vec{x}),\; \hat{p}_{bj}(t,\Vec{y})\right]=iP_{aibj}^T\delta(\Vec{x}-\Vec{y}),
\end{equation}
where $P_{aibj}^T$ is the traceless transverse projector, given by:
\begin{equation}
   \begin{split}
        P_{mnij}^T&=\frac{1}{2}\left(\delta_{im}\delta_{jn}+\delta_{jm}\delta_{in}\right)-\frac{1}{2}\delta_{ij}\left(\delta_{mn}-\frac{\partial_k\partial_l}{\Delta}\delta_{km}\delta_{ln}\right)\\
        &+\frac{1}{\Delta}\left[\frac{1}{2}\delta_{mn}\partial_i\partial_j+\frac{1}{2}\delta_{mk}\delta_{ln}\frac{\partial_i\partial_j\partial_k\partial_l}{\Delta}-\delta_{im}\delta_{ln}\partial_l\partial_j-\delta_{jm}\delta_{ln}\partial_l\partial_i\right]
   \end{split}
\end{equation}

The above procedure can be also applied to more complicated theories, when the full spectrum also describes scalar and vector modes. However, it is defined around a particular background, which in the above example is the de Sitter case.

\section{Application to polynomial deformations}\label{SecV}

Let us now apply the procedure given in \ref{SecIV} to a particular theory in which gravity is modified. For this, we will consider a self-dual action, which is deformed with a quartic interaction between the canonical variables, and given by:
\begin{equation}\label{quarticdeformed}
\begin{split}
       S[E^a_i, A_a^i]=\frac{1}{i}\int d^4x&\left[E_i^a\dot{A}^i_a-\frac{i\Tilde{N}}{2}\varepsilon^{ijk}E_i^aE_j^b\left(F_{kab}+\frac{\Lambda}{3}\varepsilon_{abc}E^c_k\right)-i\mu_D\tilde{N}(E^a_iA_a^i)^2\right.\\&\left.+\lambda^iD_aE^a_i+N^aE_i^bF^i_{ba}\right],
       \end{split}
\end{equation}
where $\mu_D$ is the coupling. By varying the action with respect to $E_a^i$ and $A^i_a$ we find the back the background equations of motion whose solution is a de Sitter Universe:
\begin{equation}\label{bcgEx}
    \tilde{N}=1 \qquad, E^a_i=\delta^a_ia(t)^2\qquad A^i_a=b(t)\delta^i_a,\qquad \lambda^i=0,\qquad N_a=0,
\end{equation}
with:
\begin{equation}
    a(t)=a_0e^{\sqrt{\frac{\Lambda_{eff}}{3}}t},\qquad b(t)=i\frac{a_0}{(1+3\mu_D)}\sqrt{\frac{\Lambda_{eff}}{3}}e^{\sqrt{\frac{\Lambda_{eff}}{3}}t}
\end{equation}
where $\Lambda_{eff}=\Lambda(1+3\mu_D)$ is the effective cosmological constant, and $a_0$ is the constant of integration. As the next step, we perturb around these solutions according to (\ref{pert1}), and (\ref{pert2}). For illustrative purposes, let us focus only on the tensor mode perturbations, and for simplicity assume that these perturbations only depend on the $x$-direction. Then, we can describe the perturbations as: 
\begin{equation}
   h_{ab}^T= \begin{bmatrix}
0 & 0 & 0\\
0 & h_1(t,x) & h_2(t,x)\\
0 & h_2(t,x) & -h_1(t,x)
\end{bmatrix} \qquad \text{and}\qquad  a_{ab}^T= \begin{bmatrix}
0 & 0 & 0\\
0 & a_1(t,x) & a_2(t,x)\\
0 & a_2(t,x) & -a_1(t,x)
\end{bmatrix} . 
\end{equation}
By expanding the action up to second order in the perturbations around the background (\ref{bcgEx}), we can notice that $a_1$ and $a_2$ are constrained. We find their constraints by varying the action with respect to them, which we then solve and substitute back into the action. After integrating by parts several times we find: 
\begin{equation}
    \begin{split}
      \mathcal{L}_T= \frac{1}{a}\left(\dot{h}_1^{2}+\dot{h}_2^{2}\right) -\frac{1}{a^{3}}\left((h_1')^{2}+(h_2')^{2}\right) -\frac{4 \,i \sqrt{3}\, h_1 \sqrt{\Lambda}\, \mu_D h_2'}{a^{2} \sqrt{3 \mu_D +1}}+\frac{2 \Lambda}{3 a} \left(3 \mu_D +1\right) \left(h_1^{2}+h_2^{2}\right).
    \end{split}
\end{equation}
In the above expression, dot denotes the time derivative and prime denotes the derivative with respect to the $x$ component. We can now notice something interesting -- the above Lagrangian density contains a term that is multiplied by an imaginary $i$, corresponding to the mixing between $h_1$ and $h_2$ components. This means that if we were to apply the standard reality conditions, the action would remain complex. 

Nevertheless, there is an alternative route which would make the above action real. One possibility is to require that $h_1$ is real, and $h_2$ is imaginary, or, that $h_1$ is imaginary and $h_2$ real. As a result, one of the modes will be a ghost field, as the sign in front of its kinetic term will switch. 

Interestingly, the above theory can be cured if one adds the mass term of the gauge field in the following way:
\begin{equation}\label{quarticdeformedbetter}
\begin{split}
       S[E^a_i, A_a^i]=\frac{1}{i}\int d^4x&\left[E_i^a\dot{A}^i_a-\frac{i\Tilde{N}}{2}\varepsilon^{ijk}E_i^aE_j^b\left(F_{kab}+\frac{\Lambda}{3}\varepsilon_{abc}E^c_k\right)\right.\\&\left.-i\mu_D\tilde{N}\left((E^a_iA_a^i)^2-E^a_iE^b_iA_a^jA_b^j\right)+\lambda^iD_aE^a_i+N^aE_i^bF^i_{ba}\right].
       \end{split}
\end{equation}
The solution of the equations of motion for the above theory is again the de Sitter Universe (\ref{bcgEx}), but now with
\begin{equation}
    a(t)=a_0e^{\sqrt{\frac{\Lambda_{eff}}{3}}t},\qquad b(t)=i\frac{a_0}{(1+2\mu_D)}\sqrt{\frac{\Lambda_{eff}}{3}}e^{\sqrt{\frac{\Lambda_{eff}}{3}}t},
\end{equation}
 where
 effective cosmological constant given by $\Lambda_{eff}=\Lambda(1+2\mu_D)$.
To obtain the Lagrangian density for the tensor perturbations we perform the same procedure as in the previous case and find: 
\begin{equation}
    \mathcal{L}_T=\frac{1}{a \left(2 \mu_D +1\right)}\left(\dot{h}_1^{2}+\dot{h}_2^{2}\right)-\frac{1}{\left(2 \mu_D +1\right) a^{3}}\left((h_1')^{2}+(h_2')^{2}\right)+\frac{2 \Lambda}{3 a}\left( h_1^{2}+h_2^{2}\right).
\end{equation}
Therefore, by assuming that the densitized triad is real, the above action describes a real graviton with two tensor degrees of freedom. 

Let us also explore scalar and vector modes in this theory at the quadratic order, performing the same decomposition as in (\ref{pert2}). Without any loss of generality, we will assume that all the perturbations are functions of time and $x$ coordinate only. 

In the case of scalar perturbations, we first find the constraint for $\Delta N$, and solve it for $l$, and substitute back into the action. Then, we find the constraint for $\beta$, solve it for $\nu$, and substitute the solution back into the action. Finally, we find the constraint for $\lambda$, and solve it in terms of $\sigma$, substituting the solution back into the action. This leaves the action to be a function of three variables, $\chi$, $\mu$ and $\psi$. We find the constraint for $\mu$, solve it for $\mu$ and substitute the solution back into the action. As a result, $\chi$ drops out from the action, and we find the following Lagrangian density:
\begin{equation}
    \mathcal{L}_S=-\frac{2 \mu_D  }{\left(2 \mu_D +1\right)^{2} a}\dot{\psi}\Delta\dot{\psi} -\frac{4 \Lambda \mu_D }{\left(6 \mu_D +3\right) a}\psi\Delta\psi
\end{equation}
We can see that by requiring that the densitized triad is real, the resulting scalar Lagrangian density is real, and propagates one scalar mode. Curiously, one can notice that this scalar mode has no gradient term. 

Finally, for the vector perturbations we apply exactly the same procedure as in subsection \ref{vecsubsub}, and find that there are no propagating vector modes for the linearized theory. 

Therefore, we can notice that our prescription can be applied to theories even beyond Ashtekar's theory. Sometimes, the reality condition do not have to match with the standard case of employing the reality of the densitized triad. Nevertheless, to find the appropriate conditions that one may take to make the theory real, one can simply write it in terms of the propagating modes.

\section{Discussion}\label{Discussion}

Ashtekar's self-dual formulation of gravity is one of the most exciting approaches to quantize gravity. In contrast to General Relativity (GR), it takes a very convenient polynomial form.  However, this comes with a price: its canonical variables and Lagrange multipliers are complex, leading ultimately to a complex action. The standard approach to remove this complexity is to impose two sets of reality conditions on the canonical variables -- the reality of the densitized triad, which then guarantees that the spatial 3-metric will be real, and the reality of the extrinsic curvature, which arises through a special relation between the gauge field and the spin connection. While these conditions reduce Ashtekar's action to GR, to date, they have been argued to be difficult to implement in theories of gravity, and do not necessarily guarantee a real theory if gravity is modified. 

In this work, we have revisited the question of how to impose reality conditions. In particular, by studying the Ashtekar's self-dual action  in Minkowski and de Sitter backgrounds, we have demonstrated  that one does not necessarily need to impose all of the reality conditions to make the theory real. Instead, we have found that the single set is necessary, corresponding to the reality of the densitized triad. The same statement can also be generalized to the presence of external source. Moreover, our approach can also be applied to all theories that are connected to the self-dual action, such as complexified Holst theory, Einstein-Cartan gravity, Pleba\'nski action, as well as any theory of gravity that can be brought to the self-dual form by means of a conformal transformation.  

However, depending on the modification, constraints change. Hence, one should not expect that the same reality conditions hold for all deformations in gravity. One way to encounter this is by studying theories on backgrounds for which conformal transformation breaks down, such as in pure $R^2$ gravity around flat spacetime. In such cases, theories should be studied in their original gravitational frames. Motivated by this, in this work, we have formulated a 3-step prescription to find appropriate reality conditions for most of the complexified theories of gravity, rooted in one of the established approaches to extract the degrees of freedom in quantum field theories and theories of gravity. In essence, this approach is very similar to other treatments of modified theories of gravity or field theories, which allows one to express the theory in terms of its propagating modes -- degrees of freedom. By doing so, one then has a clear view of the minimal set of the reality conditions that are sufficient to make the theory well-behaved.

It should be noted that due to the complex variables, self-dual gravity gives rise to the ghost degrees of freedom which can be avoided only if one applies the reality conditions. At the same time, it is well known that in higher derivative theories of gravity such as conformal gravity, one can remove the ghost modes by imposing the Neumann or Alternative boundary conditions on the metric. Therefore, there could be a potential intrinsic relation between the approaches. We will leave this for future work.

\section*{Acknowledgments}
\textit{The authors would like to thank Gregory Gabadadze for useful comments on the draft, and Jo\~{a}o Magueijo for correspondence. A. H. would like to thank Robert Brandenberger, Heliudson Bernardo, and Max Pezelle for useful discussions. A. H. would also like to thank Stephon Alexander and Brown University for the hospitality during her visit, when part of this work was done. S.A. is supported by
the Simons Foundation Award 896696.  A.H. is supported in part by the JSPS KAKENHI Grant No. JP26K17133, the
CD3 Google Seed grant, and
by the World Premier International Research Center Initiative (WPI), MEXT, Japan.}

\bibliographystyle{utphys}
\bibliography{paper}

\end{document}